\documentclass[11pt,letterpaper]{article}
\usepackage[T1]{fontenc}
\usepackage{lmodern,amsmath,amssymb,amsthm,mathtools}
\usepackage{booktabs,enumitem,microtype}
\usepackage[margin=1.08in,top=1.05in,bottom=1.04in,headheight=14pt]{geometry}
\usepackage{tikz}
\usepackage[font=small,labelfont=bf,skip=5pt,labelsep=period]{caption}
\usepackage{fancyhdr}
\usepackage[hidelinks,pdfauthor={Chao Yang and Jian Shen},
 pdftitle={Undecidability of tiling the plane by translations of two tiles},
 pdfsubject={Translational tilings of the integer lattice}]{hyperref}
\setlist{leftmargin=*,topsep=3pt,itemsep=2pt,parsep=1pt}
\newtheorem{theorem}{Theorem}
\newtheorem{lemma}[theorem]{Lemma}
\newtheorem{proposition}[theorem]{Proposition}
\newtheorem{corollary}[theorem]{Corollary}
\newcommand{\Z}{\mathbb Z}
\newcommand{\C}[1]{C_{#1}}
\newcommand{\HH}{\mathsf H}
\newcommand{\VV}{\mathsf V}
\newcommand{\one}{\mathbf 1}
\newcommand{\tst}{\mathcal R}

\newcommand{\arx}[1]{\mbox{\href{https://arxiv.org/abs/#1}{arXiv:#1}}}
\newcommand{\doi}[1]{\mbox{\href{https://doi.org/#1}{doi:#1}}}
\newcommand{\topic}[1]{\par\smallskip\noindent\textbf{#1.}\enspace}
\newcommand{\core}{\textup{co-RE}}
\newcommand{\dir}[1]{\boldsymbol{e}_{#1}}
\begin{document}
\thispagestyle{plain}
\vspace*{-3em}
\begingroup
\centering
{\LARGE\bfseries Undecidability of tiling the plane\\[3pt] by translations of two tiles\par}
\vspace{1em}
\small
{\large Chao Yang}\\[1pt]
School of Mathematics and Statistics\\
Guangdong University of Foreign Studies, Guangzhou, 510006, China\\[8pt]
{\large Jian Shen}\\[1pt]
Department of Mathematics\\
Texas State University, San Marcos, TX 78666, USA\par
\endgroup
\vspace{.25em}
\begin{abstract}
Given two nonempty finite subsets of the integer lattice $\Z^2$, can their translates tile $\Z^2$?
We prove that this problem is co-RE-complete. The two tiles may be taken to consist of
three disjoint translates of the same finite set, equally spaced horizontally in one tile
and vertically in the other. We reduce the completion of a periodic placement of straight
trominoes to this problem. The main step is to encode the prescribed trominoes by
several periodic colorings, each of which must admit a tiling by monochromatic
trominoes. We combine the resulting equations in the plane while retaining two tiles.
\end{abstract}
\noindent{\small\textit{Keywords.} Translational tiling, undecidability, straight tromino, periodic tiling.}

\section{Introduction}
A \emph{tile} is a nonempty finite subset of $\Z^2$. For subsets $A$ and $F$ of an
abelian group, write $A\oplus F$ for their sum when each element of the sum has a
unique representation. Two tiles $F_1,F_2$ tile $\Z^2$ if there are sets of translation
vectors $A_1,A_2\subseteq\Z^2$ such that
\[
                 \Z^2=(A_1\oplus F_1)\,\dot\cup\,(A_2\oplus F_2),
\]
where the union is disjoint. Either set of translation vectors may be empty.
Only translations are allowed. A tiling is \emph{fully periodic} if both sets of
translation vectors are invariant under a common finite-index subgroup of $\Z^2$.

Bhattacharya \cite[Theorem 1.1 and Corollary 1.2]{B} proved that a single
tile which tiles $\Z^2$ admits a fully periodic tiling and that the one-tile
problem is decidable. Yang and Zhang \cite[Theorem 1.3]{YZ} proved
undecidability for four tiles. The MIT--ULB CompGeom Group
\cite[Corollary 5.4]{MIT} proved co-RE-completeness for three tiles.
Demaine and Langerman \cite[Table 1]{DL} list the case of two tiles in the plane as open.

A decision problem is in $\core$ if an algorithm can recognize its negative
instances. It is $\core$-complete if, in addition, every problem in $\core$
has a computable many-one reduction to it. Let $e_1=(1,0)$ and $e_2=(0,1)$.
We call the two straight trominoes
\[
          \HH=\{0,e_1,2e_1\},\qquad \VV=\{0,e_2,2e_2\}
\]
\emph{bars}. For an integer $d$ and a set $F$, put $dF=\{df:f\in F\}$.

\begin{theorem}\label{main}
Deciding whether translates of two given tiles can cover $\Z^2$ exactly once is $\core$-complete. This holds even
for pairs of the form
\begin{equation}\label{form}
            F_1=S\oplus h\HH,\qquad F_2=S\oplus v\VV,
\end{equation}
where $S$ is a nonempty finite subset of $\Z^2$ and $h,v$ are positive integers.
\end{theorem}

A \emph{polyomino} is a finite edge-connected union of unit lattice squares.
Yang proved that translational tiling of the plane is undecidable for sets
of ten polyominoes \cite{Y10} and then for sets of nine \cite{Y9}.
Both proofs simulate Wang tiles, which are unit squares with colored
edges. Two adjacent Wang tiles must agree in color along their common edge.

Yang and Zhang \cite{YZ8} reduced the number of polyominoes to eight by
aligning the simulated Wang tiles with the lattice axes and changing the
encoding of their edge colors. They then interlaced the encodings of
several Wang tiles within a single polyomino \cite{YZ7}. This construction
proved undecidability for seven polyominoes and yielded an aperiodic set
of seven polyominoes, that is, a set that tiles the plane by translations
but admits no periodic tiling.

The two tiles in \eqref{form} have the same cardinality but may be
disconnected. Thus Theorem~\ref{main} and Corollary~\ref{period} leave
the corresponding questions for two polyominoes unresolved.

Greenfeld and Tao \cite[Theorem 1.8]{GT2} constructed an undecidable
two-tile equation in $\Z^2\times G_0$ with target $\Z^2\times E_0$, where
$G_0$ is a finite abelian group and $E_0\subseteq G_0$.
Stade \cite[Section 3.3]{Stade} obtained undecidability for two polygonal
tiles when rotations are allowed. In Theorem~\ref{main} the target is the entire
integer lattice and the two orientations in \eqref{form} are fixed.

\subsection{The reduction}
We use the following result of the MIT--ULB CompGeom Group
\cite[Theorem 5.7]{MIT}. Given a periodic collection of disjoint preplaced bars,
deciding whether the collection extends to a tiling of $\Z^2$ by bars is
$\core$-complete. The collection is specified by a finite list of bars and
two independent period vectors. A completion may have no periods.

We can take $N\Z^2$ as a lattice of periods of the preplacement, where
$3\mid N$ and $N\ge6$. Indeed, a lattice of index $d$ contains $d\Z^2$.
Take $N$ to be a suitable multiple of $3d$ and list the bars by their initial
cells modulo $N\Z^2$. A bar crossing the boundary of a period square is recorded
as one bar.

Let $\mathcal B$ denote this list. The most direct way to describe the free
region is to assign a separate color to each orbit of prescribed bars and a
common color to all remaining cells. A tiling by monochromatic bars then gives
a completion. The difficulty is to force this coloring using just the two
tiles in \eqref{form}.

To see why several colorings are useful, consider a prescribed horizontal bar.
Its indicator is the product of the indicator of three consecutive columns and
that of a single row, with coordinates taken modulo $N$. If we display both
coordinates at every cell, no bar is monochromatic. We shall read the two
indicators together in one coloring and retain only their product in another.
In this way a single coloring can record all prescribed bars without revealing
the coordinates of the free cells.

We impose finitely many equations on a set $E_0$ in a finite quotient of
$\Z^2$. Its inverse image $E$ is periodic. A tiling of $E$ by two dilated
bars gives a separate tiling for each of the colorings.

The finite encoding adapts the dependence, exclusion and counting arguments
of OpenAI \cite[Sections 3--5]{OAI}. Demaine and Langerman
\cite[Theorem 1.1]{DL} use a related encoding for a single tile in dimension
three. In the plane we use a finite quotient generated by two elements.
The infinite tiling problem lies in decomposing $E$ into bars.
The distinction between one and two unknown translation sets matters here.
Greenfeld and Tao \cite[Theorem 1.9]{GTV} proved that a
single convolution equation on $\Z^2$ with a finitely supported integer kernel
and a periodic integer right side has a periodic indicator solution whenever
it has an indicator solution.

\newpage
\subsection{Organization of the paper}
\enlargethispage{-3\baselineskip}
In Section~\ref{stack} we combine the equations on $E_0$ and the tiling
condition on $E$ into one tiling problem with two tiles. Section~\ref{lattice}
represents $E_0$ as the graph of a function and recasts the tiling of $E$
as a separate problem for each coloring.

Section~\ref{channels} gives finite tests for encoding symbols and imposing
relations among them. Section~\ref{route} shows how to make different
colorings agree on selected symbols while allowing each its own tiling.
In Section~\ref{positions} we recover the row and column coordinates
modulo $N$ up to shifts and reversals. In Section~\ref{masks} we use these
coordinates to encode the preplaced bars, prove Theorem~\ref{main} and
obtain two tiles that tile $\Z^2$ but admit no fully periodic tiling.

\section{Combining the equations in the plane}\label{stack}
For a set $F$, let $\one_F$ be its indicator. If $F$ is finite, let
$(\one_F*f)(x)=\sum_{u\in F}f(x-u)$. Thus $\one_F*\one_A$ counts
representations in $F+A$.

Greenfeld and Tao \cite[Theorem 1.15]{GT2} combine tiling equations by
adjoining a cyclic factor. Our construction uses residue classes in the plane.
The choice of representatives adapts the difference sets of Greenfeld and Tao
\cite[Section 3]{GT3} and OpenAI \cite[Lemmas 6.1 and 7.1]{OAI}.
The point requiring care is that several packings must cover the plane
simultaneously.

\begin{lemma}\label{comb}
Let $(U_i,V_i)$, $1\le i\le s$, be a nonempty list of pairs of tiles.
One can compute two tiles $U,V$ which tile $\Z^2$ if and only if there are
common sets $A,B\subseteq\Z^2$ satisfying
\begin{equation}\label{joint}
         \one_{U_i}*\one_A+\one_{V_i}*\one_B=1\qquad (1\le i\le s).
\end{equation}
If $U,V$ admit a fully periodic tiling, $A,B$ can be chosen fully periodic.
\end{lemma}
\begin{proof}
We first choose an integer $m\ge2$ and disjoint sets $W_1,\ldots,W_s$
whose union contains exactly one representative of each class modulo
$m\Z^2$. For every $i$ we require
\begin{equation}\label{diff}
     ([-m,m]^2\cap\Z^2)\setminus m\Z^2\ \subseteq\ W_i-W_i .
\end{equation}
Color the $m^2$ classes independently and uniformly with $s$ colors.
Independently add to each representative in $Q=\{0,\ldots,m-1\}^2$
a uniformly chosen vector in $m\{-1,0,1\}^2$. Let $W_i$ consist of
the resulting representatives of color $i$.

Fix a difference $d$ in the left side of \eqref{diff}. Translation by $d$
permutes the classes without fixed points. From a cycle of length $k\ge2$
choose $\lfloor k/2\rfloor\ge k/3$ disjoint successive pairs. For each
such pair the difference of its representatives in $Q$ differs from $d$
by $0$ or $\pm m$ in each coordinate. Hence at least one of the $81$ choices
of the two added vectors gives difference $d$.

The pairs are disjoint. The probability that some $i,d$ fail is at most
\[
           s(2m+1)^2\left(1-\frac{1}{81s^2}\right)^{m^2/3},
\]
which tends to zero. A finite search at each successive $m$ therefore finds
the required sets. Each $W_i$ is nonempty by \eqref{diff}.

Put
\[
       U=\bigcup_{i=1}^s(mU_i+W_i),\qquad V=\bigcup_{i=1}^s(mV_i+W_i).
\]
The coset representatives make the unions disjoint and the sums direct.
If \eqref{joint} holds, use $mA,mB$ as translation sets. Indeed, each
point has the form $mx+w$ for unique $x\in\Z^2$ and $w\in W_i$ with
unique $i$. Equation~\eqref{joint} for this $i$ covers $x$ exactly once.

Conversely, let $A',B'$ be translation sets for a tiling by $U,V$. Put
\[
             D_i=(A'+mU_i)\cup(B'+mV_i).
\]
A repeated representation of a center in $D_i$ would cover a translate
of $W_i$ twice. Thus the representations are unique and the $D_i\oplus W_i$
partition $\Z^2$. By \eqref{diff}, for $d,d'\in D_i$ we have
\begin{equation}\label{near}
       \|d-d'\|_\infty\le m\quad\Longrightarrow\quad d-d'\in m\Z^2 .
\end{equation}
In particular, the squares $d+Q$, $d\in D_i$, form a packing.

Let $L_n=[-n,n]^2\cap\Z^2$ and let $h_i(n)$ count the points of $L_n$
missed by this packing. Translating $L_n$ by a fixed vector changes
$O(n)$ points. Counting first with $W_i$ and then with $Q$ gives
\begin{align*}
          \sum_i |W_i|\,|D_i\cap L_n|&=|L_n|+O(n),\\
                         h_i(n)&=|L_n|-m^2|D_i\cap L_n|+O(n).
\end{align*}
Since $\sum_i|W_i|=m^2$, it follows that
\begin{equation}\label{holes}
             \sum_i |W_i|h_i(n)=O(n).
\end{equation}
All terms are nonnegative. For fixed $r$, only $O_r(n)$ centers in
$L_{n-r}$ give translates of $L_r$ meeting a hole of any packing,
since each hole rules out at most $|L_r|$ centers. Choose a translate
avoiding all the holes and move its center to the origin, translating
$A',B'$ together. As $r$ tends to infinity, take a diagonal subsequence
on which both indicators stabilize on every finite box. All covering
conditions at a point involve only finitely many anchors. The limit
therefore tiles by $U,V$ and every packing by $Q$ covers $\Z^2$.

If the given tiling is fully periodic, any nonempty hole set would contain
a coset of a finite-index lattice, contrary to \eqref{holes}. In this case
we use the given tiling itself.

Continue to write $A',B',D_i$ for the sets thus obtained. Two squares of
the $i$th packing sharing a unit edge have centers at distance at most $m$
in the sup norm. By \eqref{near} their centers agree modulo $m\Z^2$.
Following a lattice path shows that all of $D_i$ lies in one coset.
Coverage by $Q$ forces the whole coset.

Each anchor belongs to this coset for every $i$, since $U_i,V_i$ are
nonempty. There is at least one anchor. Thus $D_i=r_0+m\Z^2$ with the
same $r_0$ for all $i$. Now
\[
             A=(A'-r_0)/m,\qquad B=(B'-r_0)/m
\]
satisfy \eqref{joint} by uniqueness of the representations in $D_i$.
In the periodic case, intersect the period lattice with $m\Z^2$ before
dividing by $m$. The resulting lattice still has finite index.
\end{proof}

Let $\pi:\Z^2\to G$ be a surjective homomorphism onto a finite abelian
group. Let $\tst$ be a finite nonempty family of nonempty subsets of $G$,
and fix positive integers $d_1,d_2$. We call each member of $\tst$ a
\emph{test}. Consider the following two requirements on $E_0\subseteq G$.
\begin{align}
        E_0\oplus R&=G\qquad (R\in\tst),\label{test}\\
        E=\pi^{-1}(E_0)&\ \text{can be tiled by }d_1\HH\text{ and }d_2\VV .
        \label{bar}
\end{align}

\begin{lemma}\label{lift}
One can compute two tiles of the form \eqref{form} which tile $\Z^2$
if and only if some $E_0$ satisfies \eqref{test} and \eqref{bar}.
A fully periodic tiling of the two tiles yields a fully periodic tiling
in \eqref{bar}.
\end{lemma}
\begin{proof}
For each $R$ take a set $\widetilde R$ of representatives in $\Z^2$.
Fix one such set and a member $r$ of it. For each of two basis vectors
$b$ of $\ker\pi$, include one more version in which only $r$ is replaced
by $r+b$. Denote the resulting list by $\widetilde R_1,\ldots,\widetilde R_s$.
Choose the representatives sufficiently far apart that both sums
\[
      U_i=\widetilde R_i\oplus d_1\HH,\qquad
      V_i=\widetilde R_i\oplus d_2\VV
\]
are direct, also in the two modified versions. Each choice excludes just
finitely many points of an infinite coset.

If \eqref{test} and \eqref{bar} hold, take the two translation sets
$A,B$ from \eqref{bar}. For each $i$, every point $x$ has a unique
representative $r'\in\widetilde R_i$ with $\pi(x-r')\in E_0$. Thus
$E\oplus\widetilde R_i=\Z^2$, which gives \eqref{joint}.

Conversely, suppose \eqref{joint} holds. Let
\[
    e=\one_{d_1\HH}*\one_A+\one_{d_2\VV}*\one_B .
\]
As $\one_{\widetilde R_i}*e=1$ and $e$ is a nonnegative integer function,
$e$ takes only the values $0,1$. Subtracting the equations for the original
and modified representatives gives
\[
                     e(x-r)=e(x-r-b)\qquad(x\in\Z^2)
\]
for both basis vectors. Thus $e=\one_{E_0}\circ\pi$ for a set $E_0\subseteq G$.
The equations descend to \eqref{test}, and the definition of $e$ gives
\eqref{bar} with the same translation sets.

Applying Lemma~\ref{comb}, we obtain \eqref{form} with
\[
          S=\bigcup_i(m\widetilde R_i+W_i),\qquad h=md_1,\qquad v=md_2 .
\]
The sums in \eqref{form} are direct by the choice of representatives
at both stages. The horizontal span of the first tile exceeds that of
the second by $2h$, so the tiles are distinct even up to translation.
The assertion about periods follows from Lemma~\ref{comb}.
\end{proof}

\section{A finite graph of functions and its colorings}\label{lattice}
We shall arrange that $E_0$ is the graph of a function on a finite group
of inputs. Each input consists of a position and some auxiliary data.
When the auxiliary inputs are fixed, the function colors the plane.
We first explain how the coordinates are chosen so that \eqref{bar}
tests each of these colorings separately.

\subsection{Inputs and outputs}\label{coordinates}
Write $\C n=\Z/n\Z$ for $n\ge1$. Choose distinct primes $p,q\ge7$ coprime
to $N$. The position group is
\[
            G_{\rm pos}=(\C N)^2\times\C p\times\C q .
\]
We write a position as $(x,y,\xi,\eta)$. The extra residues $\xi,\eta$
will enable us to recover the order of the columns and rows modulo $N$.
The group $G$ also has two output factors $z_\xi\in\C p$ and
$z_\eta\in\C q$.

To distinguish colorings, use finitely many pairs of inputs
$(t_i,u_i)\in(\C{D_i})^2$, with distinct new primes $D_i$.
They will specify addresses in Section~\ref{route}. For each $i$ use
two cyclic factors of order $D_i^2$ in $G$, writing their elements as
\begin{equation}\label{swap}
              [t_i]+D_i z_{u_i},\qquad [u_i]+D_i z_{t_i}.
\end{equation}
Here brackets denote representatives between $0$ and $D_i-1$, and
$z_{u_i},z_{t_i}\in\C{D_i}$ are outputs. We put $z_{t_i}$ over $u_i$
so that a test varying $t_i$ can read $z_{t_i}$ without a carry.
The corresponding assertion holds for $z_{u_i}$.

Let $w$ denote the position together with all the pairs $(t_i,u_i)$.
The remaining factors encode finite symbols. We follow OpenAI
\cite[Section 3]{OAI} in calling the collection of factors for one variable
a \emph{channel}. An ordinary channel has a finite nonempty alphabet $J_j$.
A second kind of channel, called a \emph{seed}, has a single label. We
will use it to require that a condition hold somewhere on a specified line.

For each channel $j$ choose primes $a_j,b_j$ and $r_{j\ell}$, $\ell\in J_j$.
Put
\[
       P_j=\C{a_j}\times\C{b_j},\qquad
       K_j=\prod_{\ell\in J_j}\C{r_{j\ell}} .
\]
Use one copy of $P_j\times K_j$ for private inputs $(s_j,k_j)$ and
one for outputs $(c_j,\beta_j)$. We call $s_j$ the clock. The output
$c_j$ encodes the symbol through its dependence on the digits of $k_j$.
The output $\beta_j$ is used to make the covering exact.

All prime parameters are distinct and prime to $N$, except for the
specified repetitions of factors. We will require $r_{j\ell}>a_jb_j$.
The order of the choices is given in Section~\ref{primes}.
The direct product of the factors above defines $G$. The coordinates
in \eqref{swap} are taken modulo $D_i^2$ throughout.

\begin{table}[ht]
\centering\small
\caption{Coordinates used in the finite group. Each row lists inputs and their associated outputs.}
\label{symbols}
\begin{tabular}{@{}lll@{}}
\toprule
Inputs & Outputs & Purpose\\
\midrule
$x,y\in\C N$ & --- & Period of prescribed bars\\
$\xi\in\C p,\ \eta\in\C q$ & $z_\xi,z_\eta$ & Column and row tests\\
$t_i,u_i\in\C{D_i}$ & $z_{t_i},z_{u_i}$ & Comparison of different colorings\\
$s_j\in P_j$ & $c_j\in P_j$ & Clock and symbol output\\
$k_j\in K_j$ & $\beta_j\in K_j$ & Private digits and block permutation\\
\bottomrule
\end{tabular}
\end{table}

The projection onto all inputs $(w,(s_j,k_j)_j)$ is a homomorphism.
Let $H_0$ be its kernel. Include $H_0$ in $\tst$. Then $E_0\oplus H_0=G$
says precisely that $E_0$ contains one point above each input.
Henceforth the word \emph{graph} refers to this assignment of outputs to inputs.

\subsection{Placing the coordinates in the lattice}
Write $G=G_{\rm pos}\times G_{\rm aux}$. Thus $G_{\rm aux}$ contains all
outputs and all nonposition inputs, with the paired digits of \eqref{swap}
kept together. Let $M$ be the least common multiple of the orders of the
cyclic factors of $G_{\rm aux}$ other than those for $z_\xi,z_\eta$. Put
\[
           d_1=Mq,\qquad d_2=Mp,\qquad
           \Lambda=d_1\Z e_1+d_2\Z e_2 .
\]
For $(m,n)\in\Z^2$ define $\pi$ on the position factors and the two
associated outputs by
\begin{align*}
          (x,y)&=(m/d_1,n/d_2)\pmod N,\\
          (\xi,z_\xi)&=(m/d_1,n)\pmod p,\\
          (\eta,z_\eta)&=(n/d_2,m)\pmod q .
\end{align*}
Division here is by a unit modulo the indicated integer. On each remaining
pair of cyclic factors of equal order, use the two residues of $(m,n)$
in that order. Thus \eqref{swap} uses the full residues modulo $D_i^2$.
For each private prime we pair the input with its output.

The Chinese remainder theorem makes $\pi$ onto. The auxiliary projection
vanishes precisely when $M$ divides both $m,n$, $q$ divides $m$, and $p$
divides $n$. Its kernel is therefore $\Lambda$.

Each coset of $\Lambda$ has a point of position zero by surjectivity.
Choose such a point as origin and count steps $d_1e_1,d_2e_2$.
In these coordinates a point $(i,j)$ has position
\begin{equation}\label{plane}
       (x,y,\xi,\eta)=(i\bmod N,j\bmod N,i\bmod p,j\bmod q).
\end{equation}
We call this copy of $\Z^2$ the \emph{bar plane}. Every position occurs
by coprimality. A bar tiling \emph{respects} a coloring if every bar
is monochromatic.

\begin{lemma}\label{decode}
For each choice of auxiliary inputs, color the bar plane by the entire output
tuple of the graph at \eqref{plane}. Condition~\eqref{bar} holds if and
only if each such coloring admits a respecting bar tiling.
\end{lemma}
\begin{proof}
For fixed auxiliary inputs $\alpha$ and output tuple $o$, the auxiliary
coordinates $(\alpha,o)$ specify one coset of $\Lambda$. In bar coordinates
the part of $E$ in that coset is exactly the class colored $o$.
Every dilated bar lies in one coset.

For fixed $\alpha$, transfer the tilings of these classes to the same
bar plane. Their union is a tiling since the classes partition the plane.
Conversely, restrict a respecting tiling for $\alpha$ to each class and
transfer it back to its coset. Taking all $\alpha$ and $o$ gives \eqref{bar}.
\end{proof}

The tilings in Lemma~\ref{decode} may be chosen independently. In particular,
two different colorings can use different directions of bars through the
same point. This freedom will be used when we encode the prescribed bars.

\section{Encoding symbols by finite tests}\label{channels}
We need to prescribe which inputs a symbol can depend on, to exclude
certain combinations of symbols, and to require that some position on
a line has a specified property. We give the tests and their inverses
because all the tests must hold on one graph.

\subsection{Dependence and exclusion}\label{dep}
For every channel $j$ we require $c_j$ to be a function of $w,k_j$ alone.
We may also require dependence on $w$ only through a specified quotient.
For each nonzero generator of a subgroup of input shifts to be ignored,
choose a lift $g\in G$ with $c_j$-coordinate zero. Write
$H_j=\{u\in H_0:u_{c_j}=0\}$. Use the test
\begin{equation}\label{slice}
                R=(H_0\setminus H_j)\cup(g+H_j).
\end{equation}
The two parts have different input projections. Above a fixed target input
the first part covers all outputs except those having the current graph
value of $c_j$. The second supplies the value from the shifted input.
In each part the other output offsets are free. Hence \eqref{test} for
this $R$ is equivalent to invariance of $c_j$ under the generator.
This is the slice argument of OpenAI \cite[Lemma 3.1]{OAI}.

Fix $w$. A label $\ell\in J_j$ is \emph{active} at $w$ if changing just
the $\ell$th digit of $k_j$ can change $c_j(w,k_j)$.
The following test is due to OpenAI \cite[Lemma 3.2]{OAI}.

\begin{lemma}\label{exclude}
Given one designated label in each of several distinct channels, a finite
family of tests forbids simultaneous activity of those labels at every $w$.
\end{lemma}
\begin{proof}
Put the designated channels in cyclic order. For each channel $j$ on
the cycle let $j^-$ be its predecessor. Choose any map $f_j$ from
$P_{j^-}$ to the designated digit subgroup of $K_j$.
For $e=(e_j)_j\in\prod_j P_j$, take output offsets $e_j$ on the
$c_j$ and input offsets $f_j(e_{j^-})$ on the $k_j$ of the cycle.
Set all other input offsets to zero and leave the remaining output
offsets free. The union over $e$ is one test. Include it for every
choice of the maps.

Fix the target inputs. The offsets are distinguished by $e$, and all
other output coordinates are free. Exact coverage therefore means that
the map with components
\[
       e\longmapsto e_j+c_j\bigl(w,k_j-f_j(e_{j^-})\bigr)
\]
is bijective on $\prod_j P_j$, with the shift read as zero off the cycle.
If one designated label is inactive, its component determines $e_j$
immediately. The following components determine their offsets successively
around the cycle. Each off-cycle component determines its own offset.

Suppose instead that all designated labels are active at some $w$.
Choose $k_j,k'_j$ differing only in the designated digit with
$\epsilon_j=c_j(w,k_j)-c_j(w,k'_j)\ne0$. Set
\[
            f_j(0)=0,\qquad f_j(\epsilon_{j^-})=k_j-k'_j .
\]
The two arguments are distinct, so these prescriptions extend to maps.
Take $\epsilon_j=0$ off the cycle. For target private inputs $k_j$,
the vectors $0$ and $\epsilon$ have the same image. This contradicts
exact coverage. The argument includes a cycle of length one.
\end{proof}

Use at least two copies of every ordinary variable. Forbid every pair
of unequal active labels in distinct copies. Once each copy has an
active label, all its copies have the same singleton active set. We
call its member the \emph{symbol} of the variable. Lemma~\ref{exclude}
then imposes any finite relation by excluding all tuples outside it.
Repeated occurrences of one variable in a relation are identified first.
We may also forbid activity of a seed for specified values of ordinary
symbols.

\subsection{Forcing activity on a line}\label{activation}
For an ordinary channel take a one-point line, of length $L=1$, at each
$w$. For a seed vary one coordinate $v\in\{\xi,\eta,t_i,u_i\}$ of $w$
over its whole group $\C L$, holding the other coordinates of $w$ fixed.
Suppress the channel subscript and write $P=\C a\times\C b$ and $K$ for
its private groups. Choose
\[
                          b>L,\qquad a\nmid L .
\]
OpenAI \cite[Sections 4 and 5]{OAI} use a nonuniform list of offsets
with uniform marginals and a shared output for two seeds. We use separate
clocks and modify the offset of $z_v$ on the two position coordinates.

Let $\delta_u$ denote unit mass at $u\in P$. Form a list
$(e_\delta)_{\delta\in\Delta}$ in $P$ with multiplicity function
\[
       \mu=1+\delta_{(0,0)}-\delta_{(1,0)}-\delta_{(0,1)}+\delta_{(1,1)} .
\]
The multiplicities are nonnegative and $|\Delta|=ab$. Use superscripts
$a,b$ for the two components of an element of $P$.
Choose $\rho_\delta\in P$ so that both maps
\begin{equation}\label{ordering}
 \delta\longmapsto(e_\delta^a+\rho_\delta^a,e_\delta^b),\qquad
 \delta\longmapsto(e_\delta^a,e_\delta^b+\rho_\delta^b)
\end{equation}
are bijections onto $P$. For each fixed second coordinate there are $a$
entries. Enumerate them by their shifted first coordinates. Independently,
for each fixed first coordinate enumerate the $b$ entries by their shifted
second coordinates.

For $v=\xi,\eta$ put $\lambda_v=1$, and for $v=t_i,u_i$ put $\lambda_v=0$.
For every $(\tau,l,\delta)\in\C L\times K\times\Delta$, use the following
set of offsets, called a \emph{batch}.
\[
\begin{array}{c|ccc|ccc}
       &\multicolumn{3}{c|}{\text{inputs}}&\multicolumn{3}{c}{\text{outputs}}\\
       &v&k&s&c&\beta&z_v\\ \hline
 \text{offset}&\tau&l&\rho_\delta&e_\delta&0&-\lambda_v\tau
\end{array}
\]
For $L=1$ omit $v,z_v$ and $\tau$. All unlisted input offsets are zero,
and all unlisted output offsets are free. In \eqref{swap}, lift the
varied low digit by its standard representative and allow every offset
in the high digit above it. The monitored digit $z_v$ lies above the
unchanged low digit.

The union of the batches is one test. The pair $(e_\delta,\rho_\delta)$
determines $\delta$ by \eqref{ordering}, so the batches are disjoint.
There are $L|K|ab$ batches, each of size $|H_0|/(L|K|ab)$.

For fixed target inputs, a batch determines the source inputs
$v'=v-\tau$, $k'=k-l$, $s'=s-\rho_\delta$, leaving the others
unchanged. Denote the source outputs by primes. The only outputs
to be matched are
\begin{equation}\label{batch}
               (c'+e_\delta,\ \beta',\ z'_v-\lambda_v\tau) .
\end{equation}
Indeed the other offsets are then determined uniquely, including any
offset absorbing a carry in \eqref{swap}. Exact coverage is equivalent
to \eqref{batch} taking every value of $P\times K\times\C L$ once.

\begin{lemma}\label{act}
The test above forces some label to be active at some point of each
line. In particular, every ordinary channel has an active label at every $w$.
\end{lemma}
\begin{proof}
If no label is active anywhere on a line, changing one private digit
at a time shows that $c'$ is independent of $k'$. It is already
independent of all clocks. Let $Q(i,j)$ count the positions on the line
at which $c'=(i,j)\in P$.

Each first component of \eqref{batch} must occur $L|K|$ times.
For each position and each $\delta$ the $|K|$ choices of $l$ give the
same first component. Dividing by $|K|$ gives $Q*\mu=L$ on $P$.
Since $\sum Q=L$, we obtain
\[
       Q(i,j)-Q(i-1,j)-Q(i,j-1)+Q(i-1,j-1)=0 .
\]
Thus $Q(i,j)-Q(i_0,j)$ is independent of $j$. Choose $i_0$ minimizing
$Q(i,0)$. Then
\[
  Q(i,j)=\underbrace{Q(i,0)-Q(i_0,0)}_{f(i)}
               +\underbrace{Q(i_0,j)}_{g(j)} .
\]
Both functions are nonnegative and integer valued. Summation gives
$L=b\sum_i f(i)+a\sum_j g(j)$. As $b>L$, the first sum vanishes.
This forces $a\mid L$, a contradiction.
\end{proof}

\subsection{Constructing one graph for all tests}\label{forward}
We now give the inverses needed in the construction. The underlying block
permutation is that of OpenAI \cite[Section 5]{OAI}. For a seed we specify
an auxiliary output $Z_v$ and set the actual graph value to
\begin{equation}\label{offset}
                     z_v=Z_v-\lambda_v v .
\end{equation}
At the source of a batch this gives
$z'_v-\lambda_v\tau=Z'_v-\lambda_v v$. Since the target $v$ is fixed,
it suffices to invert \eqref{batch} with last entry $Z'_v$.
For a position coordinate this choice will make $z_v$ constant whenever
$Z_v=v$.

\topic{An active label}
For the selected digit of prime order $r>ab$, take $0\le n<a$ with
$bn\equiv r\pmod a$. Then $r-bn$ is positive and divisible by $a$.
Partition the digit into blocks of sizes $a$ and $b$. Keeping every other
digit fixed gives a partition of $K$. Fix one such labeled partition
for each channel and selected label, using it at every occurrence of
that symbol.

In an $a$-block label the entries by $h\in\C a$. For an input $k$ with
label $h$, put
\[
          c=(h,0),\qquad
          \beta=\text{the entry of the same block labeled }h+s^a .
\]
In a $b$-block use $c=(0,h)$ and the label $h+s^b$. Exactly the
selected digit is active.

Fix an active source position and a target $(c^*,\beta^*)$. The second
component identifies the block and the rotated label $h^*$. In an
$a$-block a source label $h$ must satisfy
\[
      h+e_\delta^a=c^{*a},\qquad e_\delta^b=c^{*b},\qquad
      h+s^a-\rho_\delta^a=h^* .
\]
Eliminating $h$ gives
\begin{equation}\label{inverse}
        e_\delta^a+\rho_\delta^a=c^{*a}+s^a-h^*,\qquad
        e_\delta^b=c^{*b}.
\end{equation}
The first bijection in \eqref{ordering} determines $\delta$.
Now $h=c^{*a}-e_\delta^a$ determines $k'$ and hence $l=k-k'$.
In a $b$-block the two equations are
$e_\delta^a=c^{*a}$ and $e_\delta^b+\rho_\delta^b=c^{*b}+s^b-h^*$.
The second bijection determines $\delta$, followed by
$h=c^{*b}-e_\delta^b$. This proves the required inversion for
every ordinary channel.

\topic{One seed}
On a line with specified active positions, partition the inactive positions
into groups of size $a$ and label each group by $\C a$. At an active
position use the preceding rule. At an inactive position of label $h$,
put $c=(h,0)$ and $\beta=k$. Define $Z_v$ by fixing the active positions
and adding $s^a$ to the label within each inactive group. Follow this
permutation by a fixed enumeration of the positions by $\C L$.
The enumeration and groups may depend on data unchanged by the test.

The target value of $Z_v$ specifies an active position or an inactive
group with a rotated label $h^*$. In the first case apply the active
inversion. In the second case \eqref{inverse} again determines $\delta$
and $h$, this time recovering the source position, while $k'=\beta^*$.
In either case the position gives $\tau$ uniquely.

\topic{Two seeds with a common output}
Let the small primes of the two seeds be $a_1,a_2$.
Partition the line into regions on each of which the set $I$ of
inactive seeds is fixed. Require the size of each region to be divisible
by $\prod_{j\in I}a_j$. Split the region into copies of
$\prod_{j\in I}\C{a_j}$, taking the empty product to have one element.

An inactive seed uses its own label in this product. Define the single
$Z_v$ by rotating each inactive label by its own clock within the copy
and then using a fixed enumeration. When one seed is tested, the other
clock is fixed. The target identifies the region and the copy. Undoing
the other rotation, if present, leaves either a known active position
or one rotated label for the seed under test. The one-seed inversion
therefore works for both tests on the same graph.

We shall use three choices when $L>2a_1a_2$ and
$L\equiv1\pmod{a_1a_2}$.
\begin{enumerate}[label=\textup{(\roman*)}]
\item Make both seeds active everywhere and take $Z_v=v$.
\item Give the two seeds disjoint active sets of positive sizes $m_1,m_2$.
Choose $1\le m_1,m_2\le a_1a_2$ by the Chinese remainder theorem so that
\begin{equation}\label{regions}
  (m_1,m_2)\equiv(1,0)\pmod{a_1},\qquad
  (m_1,m_2)\equiv(0,1)\pmod{a_2}.
\end{equation}
The first region has size divisible by $a_2$, the second by $a_1$, and
the remaining $L-m_1-m_2$ positions split into groups of size $a_1a_2$.
\item Make the first seed active at just one specified position and
the second everywhere. The inactive region has size $L-1$, divisible by $a_1$.
\end{enumerate}

\subsection{Reading all symbols in one coloring}\label{read}
The symbol of an ordinary variable is determined by a function of a
private input. Its value at one private input need not reveal the symbol.
Let $n_0=N^2pq$ be the number of positions. For each ordinary variable
use $2+n_0^2$ copies with distinct private inputs, requiring their
symbols to agree by Lemma~\ref{exclude}.

\begin{lemma}\label{single}
Fix the inputs $t_i,u_i$, all clocks and all seed inputs. There is a
choice of the remaining private inputs such that equal output tuples
imply equality of every ordinary symbol at the two positions.
\end{lemma}
\begin{proof}
For each variable assign a different copy to each pair of positions at
which its symbols differ. Fewer than $n_0^2$ copies are needed.
For such a pair the two functions of that copy's $k_j$ have different
singleton sets of active labels. Hence they differ at some common
value of $k_j$. Choose that value for the copy.

The choices are simultaneous since $c_j$ is independent of every other
private input. They separate all indicated pairs in a single output
coloring.
\end{proof}

By Lemma~\ref{decode}, if \eqref{bar} holds there is therefore a bar
tiling respecting all these symbols at once. The freedom to prescribe
the seed inputs will be needed in Section~\ref{positions}.

\section{Comparing different colorings}\label{route}
We shall use a finite list of vertices. A vertex carries ordinary
variables, pointwise relations among their symbols, and possibly
conditions on seeds for $\xi,\eta$. Different vertices require separate
tilings. We need to equate a bit at one vertex to a bit at another at
every position of the bar plane. Sending the indicators of individual
alphabet values gives the same operation for any finite alphabet.

\subsection{An address for each vertex}
Identify occurrences of the same bit at one vertex locally. For each
bit occurring at several vertices, put its occurrences in cyclic order
and require the implication from each occurrence to the next.
The cycle of implications will force equality.

Use a binary cube with one axis for each vertex and one further axis
for each directed link. Give vertex $i$ the unit vector $\dir i$
of its axis. For a link from $i$ to $j$ with private axis $r$, use the path
\begin{equation}\label{path}
 \dir i,\quad\dir i+\dir r,\quad\dir i+\dir r+\dir j,\quad
 \dir j+\dir r,\quad\dir j .
\end{equation}
Put just the transmitted bit at each internal vertex. Require one
implication along each edge, in the indicated order.

The private coordinate distinguishes internal vertices of different paths.
The two edges in direction $r$ have different fixed coordinates.
Consequently all edges are distinct, including the edges for opposite
links. A coordinate line meets the binary cube in exactly two vertices,
so different edges lie on different lines. This remains true when we
enlarge each binary axis $i$ to $\C{D_i}$.

The tests must recognize the addresses without referring to an absolute
origin in the input group. For each axis $i$ introduce three global
ordinary variables with symbols
\[
       T_i(t_i),\quad U_i(u_i),\quad S_i(t_i+u_i)\quad\text{in }\C{D_i}.
\]
Impose the indicated dependences by \eqref{slice}. For the last one
include the shift $(1,-1)$ in the two inputs. Use Lemma~\ref{exclude}
to impose
\begin{equation}\label{addr}
             T_i(t_i)+U_i(u_i)=S_i(t_i+u_i).
\end{equation}
To force $U_i$ to be nonconstant, take two seeds varying $u_i$.
Choose disjoint sets in $\C{D_i}$ of the sizes in \eqref{regions}.
Allow each seed to be active only when $U_i$ belongs to its own set.
By Lemma~\ref{act}, the image of $U_i$ meets both sets.

Let $F(z)=S_i(z)-S_i(0)$. Setting one argument of \eqref{addr} to zero gives
\[
       T_i(t)=T_i(0)+F(t),\qquad U_i(u)=U_i(0)+F(u).
\]
Substitution gives $F(t+u)=F(t)+F(u)$. Since $D_i$ is prime and
$F$ is nonzero, $F$ is bijective. Thus the tuple of values $T_i(t_i)$,
called the \emph{address}, occurs for exactly one tuple of inputs $t_i$.
Conversely, take $T_i,U_i,S_i$ to be the identity maps. The disjoint
active sets of Section~\ref{forward} then give the required seeds and
their common output $z_{u_i}$.

Give the data of each vertex its own ordinary variables. Permit dependence
on all the $t_i$ and the desired position coordinates, and require
independence of every $u_i$. Fix these variables at default symbols away
from their vertex. Only the global address variables are exempt from this
last requirement. Conditions at specified addresses are finite relations
on symbols, so Lemma~\ref{exclude} applies.

\subsection{An implication on one line}
For each axis $i$ take one further seed varying $t_i$. A line assigned
to an edge is specified by all the address coordinates except the $i$th.
If the edge carries the implication $b\Rightarrow b'$, allow the seed
to be active only
\begin{itemize}
\item at the source address when its bit $b$ is $0$, or
\item at the destination address when its bit $b'$ is $1$.
\end{itemize}
Place no restriction on unused lines.

\begin{lemma}\label{link}
These tests force the specified bits to agree pointwise. Conversely,
for consistent bits the address and comparison tests can be satisfied
so that, at fixed auxiliary inputs, their outputs depend on the position
only through the bits at the current vertex.
\end{lemma}
\begin{proof}
Fix a position and all address coordinates except the $i$th. As $t_i$
varies, each endpoint occurs once. Lemma~\ref{act} forces $b=0$ or $b'=1$.
Following each path and then its cycle proves the first assertion.

Conversely, take identity address maps and put the common bit at all
internal vertices of its paths. The two endpoint bits of an edge agree.
Exactly one endpoint qualifies for activity. To implement the one-seed
construction of Section~\ref{forward}, give the line one active position
in a fixed enumeration and partition the other $D_i-1$ positions into
groups of size $a$, where $a\mid D_i-1$ is this seed's small prime.

Assign the qualifying endpoint to the active position and the other
endpoint to a distinguished inactive position. When the bit changes,
interchange these two assignments. All other assignments stay fixed.
Rotate the inactive labels by the clock and output the index in the
\emph{fixed enumeration}. In particular we do not invert the assignment
of endpoints after rotation.

Thus a third point on the line has fixed labels and fixed output index,
even if its rotated label lands at the distinguished position. At each
endpoint the output uses only its local bit. On unused lines take all
positions active. The choices for $u_i$ are constant across the bar
plane at fixed auxiliary inputs. Tests varying $t_i$ and those varying $u_i$
monitor opposite high digits in \eqref{swap}. Each leaves the other
high offset free. Hence these prescriptions work simultaneously.
\end{proof}

At an internal vertex a tiling respecting the transmitted bit is obtained
from a tiling at an original endpoint, by retaining only the bit.
An unused address has constant data. It therefore remains to provide
respecting tilings at the original vertices, including the outputs of
their position seeds.

\section{Recovering the coordinates}\label{positions}
Use one vertex with ordinary symbols $P(\xi)\in\C p$ and $X(x)\in\C N$,
and a second with $Q(\eta)\in\C q$ and $Y(y)\in\C N$.
Use \eqref{slice} to ignore the other position coordinates, retaining
the address inputs so that the variables can take default values elsewhere.
In the forward construction the first vertex can use vertical bars,
since its symbols are constant down each column. The second can use
horizontal bars.

\subsection{The four dependence equations}
Use two seeds varying $\xi$ and two varying $\eta$. Denote their
symbol outputs by $c_{\xi,d}$ and $c_{\eta,d}$ for $d=1,2$.
At every address require
\begin{equation}\label{independent}
\begin{aligned}
 c_{\eta,d}(x,y+1,\xi,\eta,\ldots)&=c_{\eta,d}(x,y,\xi,\eta,\ldots),\\
 c_{\xi,d}(x+1,y,\xi,\eta,\ldots)&=c_{\xi,d}(x,y,\xi,\eta,\ldots).
\end{aligned}
\end{equation}
All other inputs are fixed. Each equality is one test of the form
\eqref{slice}. In the input group we can change $y$ without changing
$\eta$, and $x$ without changing $\xi$. On the bar plane a vertical
step changes both $y$ and $\eta$. Thus the first equality makes
$c_{\eta,d}$ a $q$-periodic word down a column. The second gives
a $p$-periodic word along a row. We impose these conditions only on
$c$, leaving $\beta$ and $z$ free in these tests.

Unless other choices are specified, use both seeds of each pair active
everywhere in the forward construction. Taking $Z_\xi=\xi$ and
$Z_\eta=\eta$ in \eqref{offset} gives $z_\xi=z_\eta=0$.
The remaining seed outputs are constant across positions for fixed
auxiliary inputs.

For each $h\in\C p$ send the indicator of $P=h$ to its own vertex.
Allow the first $\xi$ seed there to be active only where this bit is one.
Lemma~\ref{act} implies that $P$ takes every value, so it is bijective.
For $P(\xi)=\xi$ the first seed can be active just at $h$ and the second
everywhere. Choice (iii) in Section~\ref{forward} gives outputs depending only on
$\xi$ for fixed auxiliary inputs. Vertical bars suffice. Using the
$\eta$ seeds and horizontal bars gives the corresponding assertion for
$Q$. Both prescriptions satisfy \eqref{independent}.

\subsection{Testing runs of columns}
At a new vertex receive only a bit $C(x,\xi)$ computed at the first
coordinate vertex. Call a column selected if $C=1$. In selected columns
forbid simultaneous activity of the two $\eta$ seeds by
Lemma~\ref{exclude}. This is the \emph{column test} for $C$.

\begin{lemma}\label{run}
In a solution of \eqref{test} and \eqref{bar}, a maximal run of selected
columns cannot have length one or two. Conversely, if the selected columns
can be partitioned into triples of consecutive columns, the column test
admits the required outputs and respecting tilings. The analogous assertions
hold for rows.
\end{lemma}
\begin{proof}
Suppose a run has length one or two. Choose a column in it and fix
the address, the $u_i$ and all clocks. Temporarily fix $y=0$.
By Lemma~\ref{act} there is an $\eta_1$ at which the first $\eta$ seed
is active and an $\eta_2$ at which the second is active. At $\eta_2$
the first seed is inactive by the exclusion.

The first seed has only one private digit. Its output $c_{\eta,1}$,
as a function of that digit, is nonconstant at $\eta_1$ and constant
at $\eta_2$. Choose one digit value for which these two outputs differ.
By \eqref{independent} the difference persists for all $y$.
Fix the other seed inputs arbitrarily. Lemma~\ref{single} now supplies
ordinary inputs separating the values of $C$ in this same coloring.

A horizontal bar meeting the chosen column would meet an unselected
column. Thus in the tiling given by Lemma~\ref{decode} the whole column
uses vertical bars. All cuts between consecutive bars in such a column
are congruent modulo $3$. Since $c_{\eta,1}$ is a nonconstant
$q$-periodic word down the column, an adjacent change occurs, and it
recurs $q$ rows later. Both changes force cuts. This contradicts $3\nmid q$.

Conversely, at every selected column use the same disjoint active regions
for the two $\eta$ seeds, with the same groups and enumeration.
For fixed auxiliary inputs the outputs depend only on $C$ and $\eta$.
They agree across each selected triple in a fixed row. Use horizontal
bars on these triples and vertical bars in the remaining columns, where
the seeds have their default values. The $\xi$ seeds keep their default
values everywhere. Equation~\eqref{independent} holds and
Lemma~\ref{link} reveals only $C$ at this vertex.

For a row test interchange $(x,\xi,p)$ and $(y,\eta,q)$.
A short run would force horizontal bars and two cuts at distance $p$,
contrary to $3\nmid p$. For a partition into triples of rows, use vertical
bars in the selected triples and horizontal bars elsewhere.
\end{proof}

\topic{Why the independence of $y$ is needed}
Without the first two equations of \eqref{independent}, the following
choice would allow even an isolated selected column. Let $r(y)$ be the
representative of $y$ modulo $3$ in $\{0,1,2\}$, well defined since
$3\mid N$. In the selected column use the disjoint seed arrangement
of Section~\ref{forward} at
\[
                         t=\eta-r(y)\pmod q .
\]
Use its $c,\beta$ values at $t$, and set $z_\eta=Z(t)-t$, where $Z$
is its common permutation output. For fixed $y$ and target $\eta$, the
source is $t'=\eta-\tau-r(y)$. The last component of \eqref{batch} becomes
\[
                  Z(t')-t'-\tau=Z(t')-\eta+r(y),
\]
with $Z$ evaluated at the source clocks. This is a fixed translation
of the original output as $t'$ runs over the line. Both tests still pass.

On the bar plane, however, the three rows $3k,3k+1,3k+2$ give the
same $t=3k\bmod q$. Thus all these outputs agree on each vertical
triple. Vertical bars would suffice in the isolated column. The first
two equations of \eqref{independent} exclude this dependence
on the row residue. The other two play the same role for rows.

\subsection{The cyclic order}
For every $h\in\C p$ apply a column test to the bit indicating
\[
                        P(\xi)\in\{h,h+1,h+2\}.
\]
Compute the bit at the coordinate vertex and send only that bit to the
test vertex. Since $P$ is bijective, there are exactly three selected
columns per period $p$. By Lemma~\ref{run} they form one cyclic interval.

The intervals for $h$ and $h+1$ intersect in the inverse image of
$\{h+1,h+2\}$. Two distinct cyclic intervals of length three meeting
in two points start one step apart, since $p\ge7$. Thus $P^{-1}$
maps neighbors to neighbors. In the cyclic list of inverse images each
step is $1$ or $-1$. A change of sign would repeat a value. The row
tests have the same property as $q\ge7$. Hence for signs
$\epsilon_1,\epsilon_2\in\{1,-1\}$ and constants $c_1\in\C p,c_2\in\C q$,
\begin{equation}\label{PQ}
          P(\xi)=\epsilon_1\xi+c_1,\qquad
          Q(\eta)=\epsilon_2\eta+c_2 .
\end{equation}

It remains to determine the order modulo $N$. For each $h\in\C N$
apply the column test to the bit which is one exactly when
\begin{equation}\label{window}
             P(\xi)=r\quad\hbox{and}\quad X(x)=h+r
             \quad\hbox{for some }r\in\{0,1,2\}.
\end{equation}
By \eqref{PQ} all selected columns lie in separated windows of length
three. A proper nonempty subset of a window would contain a maximal
run of length one or two. Thus each window is full or empty.

\begin{figure}[ht]
\centering
\begin{tikzpicture}[x=.72cm,y=.52cm,font=\small]
\foreach \k/\r in {0/0,1/1,2/2,3/3,6/{p{-}1},7/0,8/1,9/2,10/3}{
  \node at (\k+.5,2.65) {$\r$};
  \draw[black!60,thin] (\k,1.1) rectangle ++(1,1);
  \draw[black!60,thin] (\k,-.25) rectangle ++(1,1);
}
\foreach \yy in {2.65,1.6,.25}{\node at (5,\yy) {$\cdots$};}
\foreach \k in {0,1,2,7,8,9}{
  \fill[black!14] (\k+.02,1.12) rectangle ++(.96,.96);
  \fill[black!14] (\k+.02,-.23) rectangle ++(.96,.96);
}
\foreach \k in {0,2,7,8,9}{\fill (\k+.5,1.6) circle (2.3pt);}
\foreach \k in {0,1,2}{\fill (\k+.5,.25) circle (2.3pt);}
\foreach \k in {0,7}{
  \draw[semithick] (\k,1.1) rectangle ++(3,1);
  \draw[semithick] (\k,-.25) rectangle ++(3,1);
}
\node[anchor=east] at (-.25,2.65) {$P(\xi)$};
\node[anchor=east] at (-.25,1.6) {Forbidden};
\node[anchor=east] at (-.25,.25) {Admissible};
\end{tikzpicture}
\caption{Two successive windows in \eqref{window} when $\epsilon_1=1$.
Dots mark selected columns. The top row has two isolated columns.
In the bottom row one window is full and the other is empty.}
\label{fig:window}
\end{figure}
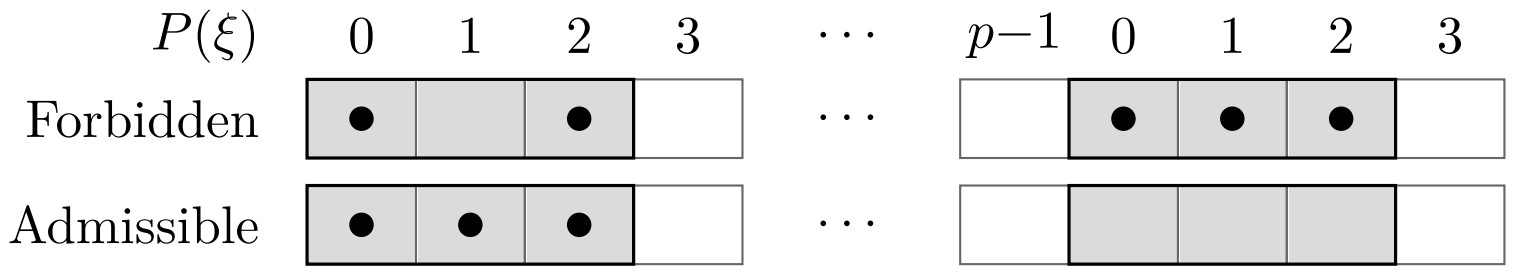

For any $x$, choose a column with that residue modulo $N$ and $P=0$.
This is possible since $(N,p)=1$. Put $h=X(x)$. The column is selected,
so the whole window is selected as in Figure~\ref{fig:window}.
The column with $P=1$ is $\epsilon_1$ steps away. Consequently
\[
             X(x+\epsilon_1)=X(x)+1,\qquad
             Y(y+\epsilon_2)=Y(y)+1 ,
\]
where the second equality follows by using $Q=0$ in the corresponding
row test and $(N,q)=1$. Iteration gives
\begin{equation}\label{XY}
         X(x)=\epsilon_1 x+X(0),\qquad Y(y)=\epsilon_2 y+Y(0).
\end{equation}

Conversely take all four coordinate functions to be identities.
The first tests select cyclic triples. In a window starting at column $i$
with $\xi=0$, condition~\eqref{window} at column $i+r$ reduces to
$i\equiv h\pmod N$ for each of $r=0,1,2$. Thus the windows are full or
empty. The row calculation has $j$ in place of $i$ and $\eta$ in place
of $\xi$. Lemma~\ref{run} supplies all the required tilings.

\section{Encoding the preplaced bars}\label{masks}
For each $B\in\mathcal B$ introduce a vertex. If $B$ is a horizontal
bar starting at $(a,b)$, compute the bits
\[
     L_B=\one_{\{a,a+1,a+2\}}(X),\qquad M_B=\one_{\{b\}}(Y)
\]
at the two coordinate vertices, respectively. All entries are taken
modulo $N$. For a vertical bar put
\[
     L_B=\one_{\{a\}}(X),\qquad M_B=\one_{\{b,b+1,b+2\}}(Y).
\]
Send $L_B,M_B$ to the vertex for $B$ and impose $I_B=L_BM_B$ there.

The reason for using a separate vertex for each bar is that the
partition by $(L_B,M_B,I_B)$ is itself tileable in the identity
coordinates. For a horizontal bar, $M_B$ is constant along a row.
The two intervals on which $L_B$ is constant have lengths $3$ and
$N-3$, both divisible by $3$. Use horizontal bars in the two intervals,
across period boundaries when necessary. For a vertical bar, $L_B$ is
constant down each column and the same two lengths permit vertical bars.

Finally send just the bits $I_B$ to a common vertex. In the identity
coordinates the zero vector corresponds to the uncovered region.
Each other nonempty class consists of the translates of one prescribed
bar by $N\Z^2$, since the prescribed bars are disjoint.

\begin{proposition}\label{equiv}
There is a set $E_0$ satisfying \eqref{test} and \eqref{bar} for the
constructed family if and only if the periodic preplacement has a
completion. A fully periodic tiling in \eqref{bar} yields a fully
periodic completion.
\end{proposition}
\begin{proof}
Suppose first that $E_0$ exists. The test $H_0$ makes it a graph.
Lemmas~\ref{exclude} and \ref{act} give well-defined ordinary symbols.
The address equations and Lemma~\ref{link} identify the required
copies at every position. Lemma~\ref{run} then gives \eqref{PQ}
and \eqref{XY} by the window argument.

At the common vertex use Lemma~\ref{single} to separate all distinct
vectors $(I_B)_{B\in\mathcal B}$ at once. The tiling from
Lemma~\ref{decode} respects this vector. Hence its bars covering the
zero class tile precisely that class. Choose integer representatives
$x_0,y_0$ of $X(0),Y(0)$ and apply the map
\[
             (i,j)\longmapsto(\epsilon_1 i+x_0,\epsilon_2 j+y_0).
\]
By \eqref{XY} it carries the zero class onto the uncovered region.
It carries every horizontal bar to a horizontal bar and every vertical
bar to a vertical bar, possibly changing the initial cell. Reinsert
the preplaced bars to obtain a completion.

If the tiling of $E$ has a finite-index period lattice, intersect it
with $\Lambda$ before passing to bar coordinates in Lemma~\ref{decode}.
The same finite-index lattice in bar coordinates works in every coset.
Intersect it with $N\Z^2$ before restricting to the zero class.
The linear part of the displayed map sends this lattice to a finite-index subgroup of
$N\Z^2$, which also preserves the preplacement.

Conversely, fix a completion. Use the identity coordinate and address maps.
Compute the indicated symbols at each vertex and put the same bit along
each path joining its occurrences. At all other addresses use the specified
defaults. For every ordinary copy use the fixed block partition for its
symbol as in Section~\ref{forward}.

Use the disjoint regions for the two seeds varying $u_i$ and the
construction of Lemma~\ref{link} for the seed varying $t_i$.
For the four position seeds use the choices of Section~\ref{positions}.
Table~\ref{dependencies} gives the possible dependence of their $c$
outputs on the position, with all auxiliary inputs fixed.

\begin{table}[ht]
\centering\small
\caption{Position dependence of the seed outputs $c$. A dash denotes
a constant function of the position.}
\label{dependencies}
\begin{tabular}{@{}lll@{}}
\toprule
Vertex & $\eta$ seeds & $\xi$ seeds\\
\midrule
Test for $P=h$ & --- & $\xi$\\
Test for $Q=h$ & $\eta$ & ---\\
Column test for $C(x,\xi)$ & $C(x,\xi),\eta$ & ---\\
Row test for $C(y,\eta)$ & --- & $C(y,\eta),\xi$\\
All other vertices and unused addresses & --- & ---\\
\bottomrule
\end{tabular}
\end{table}

These choices define one output tuple at each input. Table~\ref{dependencies}
verifies all four equations in \eqref{independent}. Each $c_j$ uses its
own private digits and the specified basic inputs only. The chosen active
labels obey all the exclusions. Each activation test fixes only its own
$c,\beta$ offsets and, for a seed, the offset of $z_v$.
The shared permutation of Section~\ref{forward} gives both inverses
when two seeds use the same $z_v$. All other output offsets are free
in that test. This proves \eqref{test} for the single graph just defined.

It remains to verify \eqref{bar}. Fix the auxiliary inputs.
For a given ordinary symbol the same labeled partition was used at
every occurrence, so all its private outputs agree wherever that
symbol agrees. By Lemma~\ref{link} the comparisons reveal only local bits.
The coordinate vertices and the tests for $P=h$ or $Q=h$ use bars
perpendicular to the direction of variation. The column and row tests
use the tilings in Lemma~\ref{run}. Each vertex for a prescribed bar
uses the interval tiling above.

At the common vertex use the prescribed bars on the nonzero classes
and the remaining bars of the completion on the zero class. This works
also if the zero class or the list $\mathcal B$ is empty. At an internal
vertex of a path retain only its bit in a tiling at an original endpoint.
At an unused address the coloring is constant. These cases exhaust all
addresses, so Lemma~\ref{decode} proves \eqref{bar}.
\end{proof}

\subsection{Order of the choices}\label{primes}
For completeness we give an order in which all the finite data can be
computed.
\begin{enumerate}
\item Choose $N$ as in Section~1. For each pair of position seeds
reserve two distinct primes $a_1,a_2$. Choose the corresponding line
length $p$ or $q$ to be a prime at least $7$, greater than $2a_1a_2$
and congruent to $1$ modulo $a_1a_2$.
\item The coordinate tests and the list $\mathcal B$ now specify all
original vertices and bit comparisons. Form the paths \eqref{path}.
For each resulting axis choose three primes for the parameters $a$ of
its two $u_i$ seeds and its one $t_i$ seed. Let $D_i$ be a prime
congruent to $1$ modulo their product and greater than twice that product.
\item Allocate the ordinary copies of Section~\ref{read}. Choose their
primes $a_j$, then every $b_j$ larger than its line length and every
$r_{j\ell}>a_jb_j$. At each stage choose new primes coprime to $N$ and
different from all previously reserved primes. Dirichlet's theorem on
primes in arithmetic progressions guarantees termination of the prime
searches.
\item Form $G,\pi,\tst$ and the two steps. Every family of maps in
Lemma~\ref{exclude} is finite and can be enumerated. Apply
Lemma~\ref{lift}, using the terminating search in Lemma~\ref{comb}.
\end{enumerate}

\begin{proof}[Proof of Theorem~\ref{main}]
Proposition~\ref{equiv} and Lemma~\ref{lift} give a computable reduction
from straight-tromino completion, which is $\core$-complete by the
MIT--ULB CompGeom Group \cite[Theorem 5.7]{MIT}. This proves hardness
even under \eqref{form}. If invalid encodings are included as negative
instances, dependent periods or overlapping bars can be detected by finite
checks and replaced by a fixed impossible preplacement. For example, repeat
horizontal bars starting at $(-3,0),(1,0),(-1,1),(-1,-1)$ modulo $9\Z^2$.
They are disjoint and occupy all four neighbors of the uncovered origin.

For the upper bound consider successive boxes $[-n,n]^2\cap\Z^2$.
Only finitely many translates of the input tiles meet a given box.
Test all subcollections for exact coverage on the box, allowing tiles
to extend outside it. A failed test certifies nontilability. If every
box passes, choose one covering for each box. A diagonal subsequence
of the two anchor indicators stabilizes on each finite set. Each cell
is covered exactly once in the limit. Thus nontilability is recursively
enumerable.
\end{proof}

\begin{corollary}\label{period}
There are two tiles of the form \eqref{form} which tile $\Z^2$ but
admit no fully periodic tiling.
\end{corollary}
\begin{proof}
The MIT--ULB CompGeom Group \cite[Corollary 5.8]{MIT} give a periodic
preplacement of straight bars having completions but no fully periodic
completion. Apply the reduction to this preplacement. A fully periodic
tiling of the resulting pair would give a fully periodic completion by
Lemma~\ref{lift} and Proposition~\ref{equiv}.
\end{proof}

\topic{Computational aspects}
The proof of the reduction requires no computational checks. The MIT--ULB
CompGeom Group \cite[Section 5.4]{MIT} report computer search and
verification of local configurations in their proof of the completion
theorem. The \emph{lean-trominoes} contributors \cite{Lean} give a Lean
formalization of the input theorem and its aperiodicity corollary,
numbered 5.10 and 5.11 in the repository.

\topic{Use of generative AI}
The authors obtained the proofs by applying the method developed in the
OpenAI manuscript~\cite{OAI} to the translational tiling problem with the
parameters fixed at dimension 2 and number of tiles 2.
OpenAI's ChatGPT assisted in developing the reduction, checking its
arguments and preparing the manuscript.

\end{document}